\documentclass[AMA,Times1COL]{WileyNJDv5}

\articletype{Research Article}

\journal{Statistics in Medicine}

\usepackage{amsmath}
\usepackage{amssymb}
\usepackage{bm}

\usepackage{booktabs}
\usepackage{longtable}
\usepackage{array}
\usepackage{colortbl}
\usepackage{pdflscape}
\usepackage{threeparttable}
\usepackage{threeparttablex}
\usepackage{makecell}
\usepackage{placeins}

\hypersetup{
  pdftitle={A Bayesian Joint Modeling Framework for Estimating Net Clinical Benefit Across Mixed Clinical Endpoints},
  hidelinks
}

\begin{document}

\title{A Bayesian Joint Modeling Framework for Estimating Net Clinical
Benefit Across Mixed Clinical endpoints}

\author[1]{Federico Macchiavelli Gir\'{o}n}
\author[1]{Andrea B. Troxel}
\author[1]{Thaddeus Tarpey}

\authormark{MACCHIAVELLI GIR\'{O}N \textsc{et al.}}

\titlemark{Bayesian Net Clinical Benefit for Mixed endpoints}


\address[1]{
  \orgdiv{Department of Biostatistics},
  \orgname{New York University Langone Health},
  \orgaddress{
    \city{New York City},
    \state{New York},
    \country{USA}
  }
}



\corres{
Corresponding author: Federico Macchiavelli Giron,
\email{federico.macchiavelligiron@nyulangone.org}
}

\abstract[Abstract]{
Clinical trials routinely collect multiple endpoints of heterogeneous types to characterize the benefits and risks of treatment. Separate analyses of individual endpoints can yield fragmented inference, ignore dependence among endpoints, and provide no direct assessment of whether treatment effects are jointly favorable across endpoints. We propose a Bayesian joint modeling framework that links multiple jointly distributed endpoints of varying types through a latent structure. The proposed Bayesian formulation uses the joint posterior distributions of treatment effects to directly estimate the probability that treatment is favorable across all selected endpoints, while accounting for associations among endpoints and uncertainty in the estimated effects. We refer to this probability as net clinical benefit (NCB). NCB provides a probabilistic summary of the overall benefit-risk profile while retaining the information contained in the individual endpoints. We evaluate the proposed framework through simulation experiments and a pharmacomechanical thrombolysis clinical trial case study with continuous, ordinal and binary outcomes. Sensitivity analyses supported the robustness of the NCB conclusions to the prior and distributional assumptions examined.
}

\keywords{
Bayesian inference,
benefit-risk assessment,
joint modeling,
mixed endpoints,
net clinical benefit,
clinical trials
}

\maketitle

\newpage

\section{Introduction}\label{introduction}

Clinical trials collect multiple endpoints to
characterize treatment effects on many domains including symptoms, physiologic measures, physical function, and safety\cite{dmitrienko2011mixtures,bretz2011}. A treatment may improve symptoms or function, captured as efficacy endpoints, while increasing the risk of adverse events. Investigators and clinicians must then try to synthesize these effects to evaluate whether the observed benefits justify the associated harm. Jointly evaluating multiple endpoints helps inform this evaluation, but standard statistical analyses do not directly combine evidence across multiple clinical endpoints. Separately analyzing each endpoint using an endpoint-specific model (e.g., a linear model for continuous endpoints, a logistic or probit model for binary events, an ordinal regression model for ordered categorical endpoints, and a survival model for time-to-event endpoints) characterizes individual components of treatment response, but does not directly quantify the likelihood that multiple endpoints of treatment effect simultaneously meet benefit-risk criteria. Separate analyses also do not model the dependence between treatment-effect estimates among endpoints measured on the same participant.

Researchers have extensively studied multiple endpoints in clinical trials. Classical multivariate testing procedures, including Hotelling-type tests, enable joint inference across continuous endpoints but focus on global hypothesis testing rather than a clinically interpretable benefit-risk summary~\cite{hotelling1931generalization}. O'Brien proposed a rank-based global test combining endpoint-specific ranks into a subject-level score~\cite{obrien1984multiple}, while Follmann developed a one-sided multivariate testing procedure designed for alternatives with consistent treatment effects across endpoints~\cite{follmann1996}. These methods highlighted the importance of joint assessment, particularly when several modest endpoint-specific effects may collectively support treatment
benefit. However, these methods primarily test global hypotheses and do not establish that treatment effects on all endpoints simultaneously meet a prespecified benefit-risk criteria. 

Composite and pairwise comparison methods provide a more clinically
interpretable alternative. Generalized pairwise comparisons compare
treated and control patients across prioritized endpoints and produce
summaries such as the proportion in favor of treatment~\cite{buyse2010}. Related win-statistic approaches compare patient pairs according to a prespecified hierarchy of clinical endpoints~\cite{pocock2012}. Extensions to these methods reduce dependence on strict prioritization and preserve information across multiple endpoints~\cite{verbeeck2019}. In prioritized win-statistic approaches, a pairwise comparison can favor a treatment despite worse outcomes on lower-ranked endpoints.

Our net clinical benefit (NCB) approach requires treatment effects on every selected endpoint jointly to meet
specified criteria. This NCB is quantified by a probability that is estimated using a joint model for the full multivariate endpoint vector. Shared latent variables, correlated random effects, and latent representations are used to induce dependence among endpoints while preserving endpoint-specific likelihoods appropriate for each data type~\cite{mcculloch2008, li2016}. Within the broader benefit-risk literature, Bayesian joint models have been
used to estimate posterior probabilities that treatments satisfy
prespecified efficacy and safety criteria~\cite{costa2018bayesian}.
Li and colleagues proposed a Bayesian latent-trait model for
individual-level benefit-risk assessment, combining mixed endpoints
with patient preference weights~\cite{li2019}. With a preference-weighted approach, the assessment depends on the elicited weights and partial value functions. However, uncertainty in the elicited weights and partial value functions can lead to different treatment recommendations from the same clinical data.

The concept of NCB provides a way to express the overall balance of treatment benefit and harm. Early clinical formulations of NCB used weighted differences between reductions in adverse disease endpoints and increases in treatment-related harms, such as Singer et al.'s~\cite{singer2009ncb} comparison of anticoagulants in thromboembolism clinical trials. Patient-level extensions have used separate predictive models for efficacy and safety risks to estimate individualized benefit-risk tradeoffs~\cite{salisbury2013selecting}. These formulations are clinically intuitive but often depend on externally chosen weights. 

We propose a Bayesian joint modeling framework for estimating NCB using multiple endpoints. This framework preserves the endpoint-specific models while providing a single, easily interpretable probabilistic summary of whether the treatment effects jointly
satisfy the specified benefit-risk criteria. The motivating clinical context is the evaluation of interventions for venous thromboembolism, where trials may collect continuous physiologic or patient-reported endpoints, ordered endpoints, and safety events such as bleeding. Threshold sensitivity analysis examines how the resulting NCB changes with the minimum efficacy benefits required and the degree of safety worsening tolerated. 

The remainder of this paper is organized as follows. Section \ref{methodology} develops the joint likelihood model and the NCB estimand. Section \ref{simulation-study} presents a simulation study evaluating parameter recovery, posterior uncertainty, NCB finite-sample behaviors and sensitivity analyses in a variety of settings. Section \ref{thrombolysis-case-study} presents the thrombolysis case study called ATTRACT describing the clinical background and NCB results along with a sensitivity analysis. Section \ref{discussion} concludes with a discussion and possible extensions.

\section{Methodology}\label{methodology}

We consider a randomized two-arm clinical trial in which \(n\) subjects,
indexed \(i = 1, \ldots, n\), are assigned to an active treatment (\(T_i = 1\)) or to a
control arm (\(T_i = 0\)). We record a vector of $p$ clinical endpoints for each subject, $\bm{Y}_i = (Y_{1,i},Y_{2,i}, \dots, Y_{p,i})^\top$. The joint distribution of these endpoints is specified by a multivariate latent vector 
\begin{equation}\label{z}
\bm{Z}_i = (Z_{i,1},\dots, Z_{i,p})^\top \sim N(\bm{0}, \boldsymbol{\Omega}),
\end{equation} 
where \(\boldsymbol{\Omega}\) is a correlation matrix. The model generates the observed endpoints through $Y_{i,j} = \tilde{h}_j(T_i, Z_{ij})$ and the functions $\tilde{h}_j$ determine the distribution of the $j$th endpoint. For the development in this paper, the \(\tilde{h}_j\) will be related to the inverse link functions $h_j$ in the generalized linear model setting and we will write
\begin{equation}\label{hj}
\tilde{h}_j(T_i, Z_{ij}) = h_j(\alpha_{0j} \pm \beta_j T_i + \alpha_{1j} Z_{ij}).
\end{equation}
Throughout, we illustrate using $p=3$ endpoints, one each of continuous, ordinal, and binary, denoted using the subscripts \(c\), \(o\), and \(b\) respectively. \eqref{hj} uses the positive sign for the continuous endpoint and the negative sign for the binary and ordinal endpoints in order to preserve consistent interpretation of benefit. For continuous outcomes, $h_c=h_j$ corresponds to the identity function, with \(\alpha_{1j} = \sigma_c\). For an ordinal endpoint, \(h_o=h_j\) is an ordered threshold
function that uses cutpoints to assign its argument to one
of \(K\) ordered categories. For a binary endpoint, \(h_b = h_j\) is a threshold function with \(\alpha_{1b}=1\), giving \(Y_{b,i}=\mathbf{1}\{\alpha_{0b} - \beta_bT_i+Z_{ib}>0\}\). The intercepts \(\alpha_{0c}\) and \(\alpha_{0b}\) are denoted by \(\alpha_c\) and \(\alpha_b\), respectively, in the submodels below. This modeling framework can easily incorporate covariates, but for the sake of exposition, we illustrate only the treatment indicator below.

Our illustration considers the cardiovascular and thromboembolic trial described in Section \ref{thrombolysis-case-study}.
This illustration has the following endpoints: a continuous venous clinical severity score (VCSS) efficacy endpoint \(Y_{c,i} \in \mathbb{R}\) that assesses severity of chronic venous disease~\cite{rutherford2000vcss, Passman2011} with higher values indicating worse severity, 
an ordinal endpoint \(Y_{o,i} \in \{1, \ldots, K\}\) that captures post-thrombotic syndrome severity using the Villalta scale~\cite{villalta1994,Kahn2009}, with \(K\) ordered categories of increasing disease severity and a binary endpoint \(Y_{b,i} \in \{0, 1\}\) records the incidence of an adjudicated bleeding event as a measure of intervention safety.

The treatment-effect vector \(\boldsymbol{\beta} = (\beta_c,\, \beta_o,\, \beta_b)^\top\) captures the active treatment effect \(\beta_c\) on the continuous endpoint, the effect \(\beta_o\) on the ordinal endpoint via an ordered-probit model, and the effect \(\beta_b\) on the binary endpoint via a probit model. We characterize a favorable net clinical benefit by \(\{\beta_c > \tau_c\), \(\beta_o > \tau_o\), \(\beta_b > \tau_b\}\), for a choice of clinically relevant thresholds \(\tau_c, \tau_o, \tau_b\). The thresholds \((\tau_c,\,\tau_o,\,\tau_b)\) define the minimum directional requirements to declare a net clinical benefit. For example, \(\tau_c = \tau_o=\tau_b=0\) requires a favorable active treatment effect on every endpoint, with no minimum required effect size and no tolerated worsening. Non-zero thresholds impose either a minimum required benefit or an allowable degree of worsening, depending on endpoint orientation. Because the multiple endpoints are measured for each individual, the matrix \(\boldsymbol{\Omega}\) models the associated correlations between the latent variables defining the endpoints, with off-diagonal pairwise correlations denoted as \(\rho_{cb}\), \(\rho_{co}\), and \(\rho_{bo}\). The full model parameter vector is denoted \(\boldsymbol{\theta}\), and \(\pi(\boldsymbol{\theta})\) denotes its prior distribution.

\subsection{Joint Likelihood Model}\label{joint-likelihood-model}
\noindent
\emph{Continuous submodel.} The continuous submodel follows from \eqref{hj} by taking \(h_c\) to be the identity function. Here, \(\alpha_c\) is the control-arm mean, \(\beta_c\) is the treatment effect on the continuous scale (positive values correspond to treatment
benefit), and \(\sigma_c = \alpha_{1c}\) is the error standard deviation.
Thus, we can write
\begin{equation}\label{yc1}
Y_{c,i} = \alpha_c+ \beta_c T_i + \sigma_cZ_{c,i},
\end{equation}
with i.i.d. \(Z_{c,i} \sim \mathcal{N}(0,1)\).

\noindent
\emph{Ordinal submodel.} The ordinal endpoint submodel also follows from \eqref{hj} by taking \(h_o\) to be an ordered threshold function. Let \(-\infty = \kappa_0 < \kappa_1 < \cdots < \kappa_{K-1} < \kappa_K = \infty\)
denote ordered cutpoints defining the categories and let
\begin{equation}\label{yo1}
Y_{o,i}
=
\sum_{k=1}^{K}
k\,\mathbf{1}\{
\kappa_{k-1}<-\beta_oT_i+Z_{o,i}\leq\kappa_k
\},
\end{equation}
with i.i.d. \(Z_{o,i} \sim N(0,1)\) and $\mathbf{1}\{\cdot\}$ is the indicator function. The intercept is omitted from this model for identifiability.
The treatment effect \(\beta_o\) shifts the distribution, with \(\beta_o > 0\) corresponding to a shift toward lower (better) categories.

\noindent
\emph{Binary submodel.} The binary safety event submodel follows from \eqref{hj} by taking \(h_b\), it follows that \(h_b(x)=\mathbf{1}(x>0)\), with \(\alpha_{1b}=1\) and
\(\alpha_{0b}=\alpha_b\), we can write:
\begin{equation}\label{yb1}
   Y_{b,i} \;=\; \mathbf{1}\{\alpha_b - \beta_b\ T_i + Z_{b,i}>0\},
\end{equation}
where \(Z_{b,i}\) is the binary component of the latent vector \(\bm{Z}_i\) in \eqref{z}. The treatment effect coefficient \(\beta_b\), is on a probit scale. As defined, a positive value indicates lower probability of the adverse event.

\emph{Joint likelihood factorization.} The joint log-likelihood factorizes by the chain rule of probability as \begin{equation}\label{likelihood-factorization}
\log p(Y_{c,i},Y_{b,i},Y_{o,i}\mid T_i,\boldsymbol{\theta})
= \log p_c(Y_{c,i}\mid T_i,\boldsymbol{\theta})
+ \log p_{b \mid c}(Y_{b,i}\mid Y_{c,i},T_i,\boldsymbol{\theta})
+ \log p_{o \mid c, b}(Y_{o,i}\mid Y_{c,i},Y_{b,i},T_i,\boldsymbol{\theta}),
\end{equation}
where $\log$ denotes the natural logarithm. 

The ordinal density \(p_o\) in~\eqref{likelihood-factorization} involves integration over the latent variable corresponding to the binary safety endpoint. This integral is evaluated using Gauss-Legendre quadrature. The Supplementary Material (\ref{supp:conditional-likelihood}) provides the conditional distributions and quadrature construction.

\emph{Prior distributions and identifiability constraints.}
We specify the following weakly informative priors: 
\begin{equation}\label{prior-distributions}
\begin{gathered}
\beta_c,\;\beta_b,\;\beta_o
\sim \mathcal{N}(0,\sigma_\beta^2),\\
\alpha_c,\;\alpha_b
\sim \mathcal{N}(0,\sigma_\alpha^2),\\
\sigma_c
\sim \mathcal{N}_+(0,\sigma_\sigma^2),\\
\kappa_k
\sim \mathcal{N}(0,\sigma_\kappa^2),
\quad k=1,\ldots,K-1,
\quad \kappa_1<\cdots<\kappa_{K-1},\\
\mathbf{L}_{\Omega}
\sim \mathrm{LKJ\_Cholesky}(\eta),
\end{gathered}
\end{equation}
where \(\mathbf{L}_{\Omega}\) is the lower Cholesky factor of
\(\boldsymbol{\Omega}\), and the Lewandowski-Kurowicka-Joe (LKJ)\cite{lewandowski2009generating} prior with \(\eta > 0\) regularizes the correlation matrix toward the identity as \(\eta\) increases. 

Identifiability is ensured by: (i) fixing the variances of the latent variables in \eqref{z} underlying the binary and ordinal endpoints to 1 (probit convention); (ii) fixing the ordinal baseline location to 0 and absorbing the control-arm level into the cutpoints. The Cholesky parametrization ensures that \(\boldsymbol{\Omega}\) is a valid positive-definite correlation matrix. Default hyperparameter values used in both the simulation study and the ATTRACT application are: \(\sigma_\beta = 2\), \(\sigma_\alpha = 2\), \(\sigma_\sigma = 2\), \(\sigma_\kappa = 1\), \(\eta = 2\). Section \ref{sensitivity-analysis} describes sensitivity analyses addressing the choice of prior distributions. On the probit scales, a treatment effect with magnitude near 2 represents a large shift in event probability or ordinal category propensity; assigning \(\sigma_\beta = 2\) therefore leaves room for clinically large effects while discouraging implausibly extreme
latent-scale effects. The narrower cutpoint prior stabilizes the
ordered-probit parameterization in sparse ordinal categories, and the
LKJ prior with \(\eta = 2\) mildly shrinks residual correlations toward
zero while still allowing substantial dependence among endpoints.

\emph{Posterior computation.} The model is implemented in Stan
\cite{carpenter2017stan} and fit using a
Hamiltonian Monte Carlo algorithm. We jointly sample all three
treatment effects and the full correlation matrix.
The \(Q = 15\) GL nodes and weights are precomputed in R and passed to
Stan as fixed data. Posterior sampling uses 4 chains, 2000 total
iterations per chain with 1000 warmup iterations, yielding 4000
post-warmup draws; target acceptance rate is \(\delta = 0.95\) and
maximum tree depth is 12. Section \ref{performance-metrics} describes the convergence and diagnostic summaries used to evaluate these fits.

\emph{Use of artificial intelligence tools.} ChatGPT (OpenAI) was used during manuscript preparation to help refine wording and sentence structures, develop selected code functions and organize project files for sharing. The latest available models were used at the time of access. The corresponding author reviewed and revised the AI-assisted material and take full responsibility for its accuracy and its incorporation into the manuscript. 

\subsection{Net Clinical Benefit
Estimand}\label{net-clinical-benefit-estimand}

For the three-endpoint model developed above, we define NCB as the posterior
probability that the endpoint-specific treatment effects jointly satisfy
prespecified directional criteria:
\begin{equation}
\label{ncb.defn}
\mathrm{NCB}(\tau_c,\tau_o,\tau_b)
=
\Pr\!\left(
\beta_c > \tau_c,\;\,
\beta_o > \tau_o,\;\,
\beta_b > \tau_b
\;\middle| \text{data}
\right).
\end{equation}
The thresholds $(\tau_c,\tau_o,\tau_b)$ specify the treatment-effect requirements for the continuous efficacy, ordinal clinical severity, and binary safety endpoints, respectively. Varying the threshold values ($\tau$) allows the NCB estimand to represent different clinically relevant requirements for benefit and risk. In Bayesian terms, the posterior distribution describes uncertainty about the unknown treatment effects after accounting for the observed data, model, and prior assumptions. NCB is the share of the posterior distribution in which all three treatment effects meet their prespecified thresholds. For example, if we considered only the continuous endpoint and \(\Pr(\beta_c > \tau_c \mid \text{data}) = 0.89\), then, given the observed data, model, and priors, there is an 89\% probability that the treatment improves the population mean outcome (relative to control) by more than the prespecified threshold \(\tau_c\). Because \(\beta_c\) is a fixed but unknown population quantity, this probability describes our uncertainty about \(\beta_c\), obtained by combining the prior distribution for \(\beta_c\) (specified before observing the data) with the observed data through the likelihood.

\emph{Zero-threshold reference estimand.} In this paper, the primary
estimand used in the simulation study and the
application is the zero-threshold NCB: \[
\mathrm{NCB}(0, 0, 0)
\;=\;
\Pr\!\left(\beta_c > 0,\;\; \beta_o > 0,\;\; \beta_b > 0 \;\middle|\; \text{data}\right).
\] At this zero-threshold reference, NCB is the posterior probability that treatment simultaneously improves the continuous efficacy endpoint in any degree, shifts the ordinal endpoint toward a less severe category in any degree, and reduces the probability of the adverse binary safety event. The zero-threshold NCB imposes no minimum required effect size on any dimension and no tolerated worsening. It provides a clean reference estimand whose finite-sample behaviors can be
evaluated without requiring clinical input on effect-size thresholds,
and whose behavior as a function of the data-generating parameters is
directly interpretable. For fixed thresholds, if the posterior distribution concentrates around the true treatment effects as sample size increases, NCB approaches one when all true effects strictly exceed their thresholds, and zero when at least one falls strictly below its threshold~\cite{vanderVaart1998}.

When the posterior distribution of at least one treatment effect coefficient is concentrated below zero, \(\mathrm{NCB}(0, 0, 0)\) will be low. This low probability is by design, as the posterior probability of simultaneous benefit is limited by the endpoint with the least evidence of benefit. For example, in the ATTRACT trial (Section~\ref{attract}), pharmacomechanical catheter-directed thrombolysis (PCDT) was associated with a higher incidence of major bleeding within 10 days than anticoagulation alone~\cite{vedantham2017}. This means that there is little evidence that thrombolysis reduces risk of bleeding. Despite the possibly increased bleeding risk, clinicians still widely utilized this treatment due to its benefits. It stands to reason that there is certain degree of risk that is acceptable given the benefits. 

To address this challenge, physicians and patients can specify a maximum tolerable risk and a corresponding level or minimum benefit for each endpoint and evaluate the NCB at those levels. Physicians and patients together determine the degree of risk/benefit that is acceptable for treatment and Section \ref{threshold-contour-approach} describes a threshold contour approach to facilitate that conversation. This approach becomes a useful inferential tool: by evaluating \(\mathrm{NCB}(\tau_c, \tau_o, \tau_b)\) over a range of \(\tau_b >0\), the analysis reveals what level of bleeding worsening, if accepted, would yield a favorable overall benefit-risk balance. The formal selection of clinically justified threshold values from patient-preference data or decision-analytic criteria is an important direction for future work, and is discussed in Section \ref{discussion}.

\subsection{Threshold Contour Approach}\label{threshold-contour-approach}

Rather than committing to a single threshold for the NCB coefficients
before analysis, investigators can use a threshold contour approach as introduced by He et al.~\cite{he2012} and extended to the Bayesian
joint modeling context by Costa and Drury~\cite{costa2018bayesian}. The key idea
is to treat the thresholds as arguments and evaluate
\(\mathrm{NCB}(\tau_c, \tau_o, \tau_b)\) over a 3-dimensional range of clinically plausible values, representing the results as a set of contour panels. Different stakeholders can locate their relevant thresholds and find the corresponding NCB posterior probability directly. He et al.~\cite{he2012} framed the same quantity as the probability of technical success (termed POTS) and used it for phase III dose selection based on joint efficacy and safety requirements.

We construct the NCB contour plots as follows: let \(\mathcal{G}_c\), \(\mathcal{G}_o\), \(\mathcal{G}_b\) be grids of threshold values for each endpoint. For every combination
\((\tau_c, \tau_o, \tau_b) \in
\mathcal{G}_c \times \mathcal{G}_o \times \mathcal{G}_b\) we compute
\(\widehat{\mathrm{NCB}}(\tau_c, \tau_o, \tau_b)\) from the posterior sample (Section \ref{threshold-contour-approach}). Because the full three-dimensional
surface cannot be displayed in a single panel, we represent it as a
matrix of two-dimensional heatmaps: for each fixed value of
\(\tau_c\) in a small discrete set, a panel shows \(\widehat{\mathrm{NCB}}(\tau_c, \cdot, \cdot)\) as a color map over \((\tau_o, \tau_b)\), with contour curves at probability levels such as 30\%, 50\%, 70\%, and 90\%. This directly extends the approach of Costa and Drury~\cite{costa2018bayesian} from two to three threshold dimensions.

\emph{Reading the contour panels.} 
For a given set of stakeholder (e.g., regulators,
clinicians, patients) endpoint coefficient thresholds \((\tau_c^*, \tau_o^*, \tau_b^*)\)
the corresponding NCB posterior probability can be read off from the contour plots.
For a posterior probability decision cutoff \(\gamma\in(0,1)\), the intervention
meets the NCB decision criterion at threshold combinations
where the posterior NCB probability is at least \(\gamma\).
This decision threshold creates a corresponding boundary contour at
\(100*\gamma\%\). Different stakeholders can 
then obtain conclusions based on their specific threshold requirements.
This approach does not require prior agreement on a single threshold and is
consistent with broader calls to make patient and stakeholder
preferences explicit when clinical decisions depend on benefit-risk
tradeoffs\cite{Kim2020}. Figure \ref{fig:fig-contour-attract} shows an applied example, where the ATTRACT contour surface displays how NCB changes as the tolerated degree of bleeding worsening varies while efficacy thresholds are held fixed. The vertical axis, \(-\tau_b\), shows how much worsening in bleeding risk the threshold allows on the probit scale; larger values of indicate greater tolerance for increased risk.

This approach has three practical advantages over specifying fixed
thresholds before analysis. First, it makes the sensitivity of the NCB
conclusion to threshold choice visible: a contour surface with high
probability across a wide region of the threshold space indicates robust
evidence, while one concentrated near the origin indicates that the
conclusion is sensitive to the threshold choice. Second, it separates the
statistical analysis from the clinical judgment: the statistical team
produces the contour surface from the posterior, and stakeholders apply
their own requirements. Third, it allows heterogeneous stakeholder
perspectives to be represented simultaneously in a single figure.

\section{Simulation Study}\label{simulation-study}

We conducted a simulation study to evaluate treatment-effect recovery, computational performance of the proposed joint model, and NCB behavior across four predefined treatment scenarios and a range of sample sizes. We implemented data generation and simulation workflows in R and performed model fitting and posterior computation in Stan.

\subsection{Data Generating Mechanism}\label{data-generating-mechanism}

Data were simulated from the joint model described in Section \ref{joint-likelihood-model}. The design was chosen to evaluate whether the model can recover the treatment-effect vector and translate that recovery into a calibrated posterior NCB probability when one endpoint drives the strength of the benefit-risk profile. The simulation varied sample size per arm with five different settings \(n = (50, 150, 300, 450, 600, 1000)\) subjects per arm; the ordinal outcome had \(K = 4\) categories with balanced population cutpoints \(\boldsymbol{\kappa}_0 = (-0.84,\; 0,\; 0.84)\) chosen so that each category contains approximately 25\% of the population under the null. Endpoints were generated under the model in Section \ref{joint-likelihood-model}, with latent variable correlations \(\rho_{cb} = 0.30\), \(\rho_{co} = -0.40\), \(\rho_{bo} = 0.20\). We additionally 
ran simulations under an equicorrelation structure for the latent variables using a correlation range of \(\rho=0\) to \(0.9\)
in increments of \(0.1\), under the moderate treatment-effect
scenario at \(n=300\) per arm, to examine 
the impact of correlation on NCB. Each simulated dataset was fit using the posterior computation procedure described in Section \ref{methodology}.

\subsection{Scenarios}\label{scenarios}

Table \ref{tab:tab-sim-scenarios} presents four treatment effect scenarios. The \emph{Null} scenario sets all treatment effect coefficients to zero, the \emph{Strong} scenario is set to the largest favorable values considered (i.e., largest coefficient value) for each treatment effect, while \emph{Weak} and \emph{Moderate} are intermediate values between these. Favorable treatment effects satisfy \(\beta_c > 0\), \(\beta_b > 0\), and \(\beta_o > 0\). Across simulation scenarios, we vary the treatment effects and sample sizes while holding the latent correlations fixed. For each scenario by sample size combination, 1000 independent datasets were simulated using the data generation treatment effects specified in Table \ref{tab:tab-sim-scenarios}

\subsection{Performance Metrics}\label{performance-metrics}

In our simulation study we evaluated treatment-effect recovery using the bias and standard deviation of the posterior mean estimates. For each scenario and sample size, bias was calculated as the average posterior mean estimate over the 1,000 simulated datasets minus the true treatment effect. The standard deviation summarizes how much these estimates varied among the simulated datasets. Posterior NCB summaries were used to examine how evidence for simultaneous benefit changed with treatment-effect strength and sample size.

We also report standard Bayesian computation diagnostics for each fitted
model. We assessed convergence via the split-\(\hat{R}\) statistic
(threshold \(< 1.01\)), bulk and tail effective sample size (threshold
\(> 400\)), divergent transitions, and visual inspection of trace plots
\cite{gelman1992rubin, brooks1998gelman, carpenter2017stan}. Briefly,
split-\(\hat{R}\) compares within-chain and between-chain variation to
assess whether parallel chains have mixed to a common posterior
distribution, while effective sample size quantifies the amount of
independent posterior information after accounting for autocorrelation.
Divergent transitions are Hamiltonian Monte Carlo (HMC) warnings that the
numerical trajectory has encountered problematic posterior geometry, so
their absence is used as evidence against major unresolved sampler
pathologies. Posterior visualization is treated as part of the Bayesian
workflow rather than as a cosmetic summary step
\cite{gabry2019visualization}. The simulation results are summarized in Section~\ref{results} in Table~\ref{tab:tab-param-recovery} and Figures~\ref{fig:perfit-recovered-beta} and \ref{fig:sample-size-ncb}.

\subsection{Results}\label{results}

\begin{figure}[!ht]
\centering
\caption{Per-fit treatment-effect estimates across simulation scenarios.}
\label{fig:perfit-recovered-beta}

\includegraphics[width=0.95\linewidth]{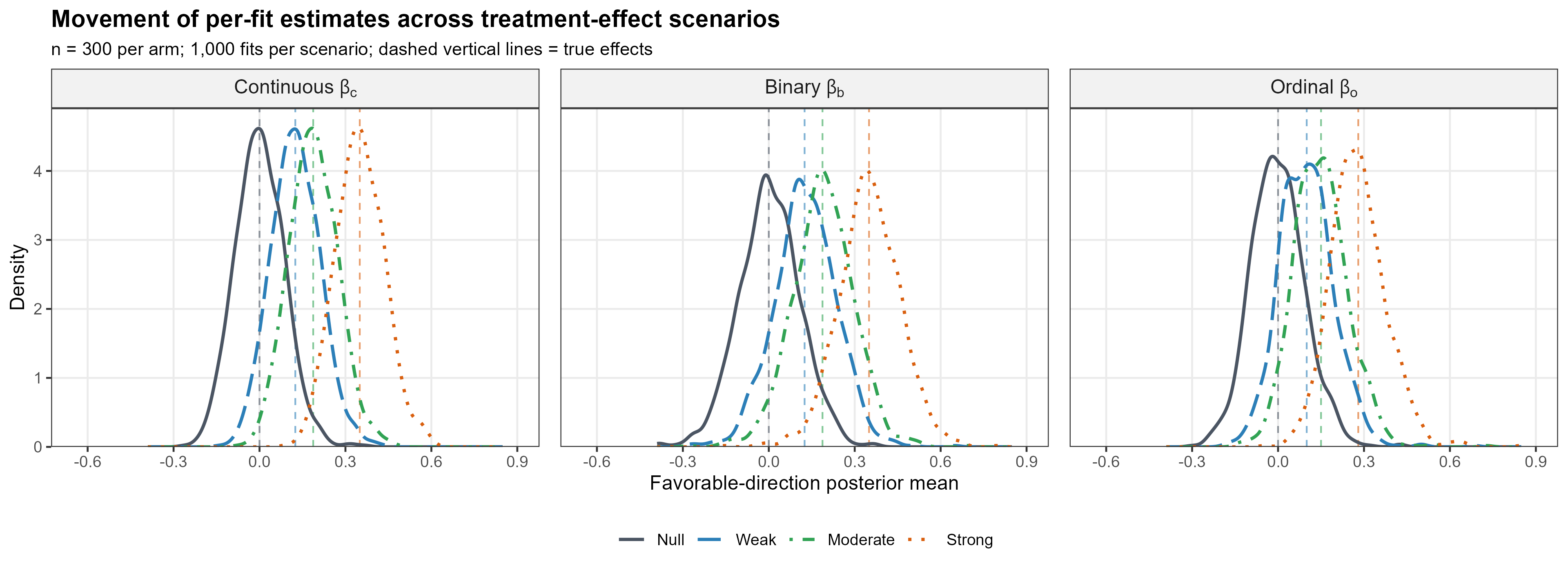}

\par\smallskip
\begin{minipage}{0.95\linewidth}
\footnotesize
Densities show distributions of favorable-direction
treatment-effect posterior means across 1000 completed simulation
fits per scenario at \(n=300\) per arm. Panels (left to right) correspond to the
continuous, binary, and ordinal endpoints. Colors and line types
distinguish the null, weak, moderate, and strong scenarios.
Colored dashed vertical lines mark the corresponding true
treatment effects. All panels use common axis limits and a
common kernel density bandwidth.
\end{minipage}
\end{figure}

Across the simulations, treatment effect recovery was stable for the each endpoint effect.
Figure~\ref{fig:perfit-recovered-beta} shows the per-fit distributions
of recovered treatment-effect estimates at \(n = 300\) per arm, with the
true data-generating values marked by dashed vertical lines. The
distributions are centered near the corresponding true values across the
null, weak, moderate, and strong scenarios. Table~\ref{tab:tab-param-recovery} shows little bias in the treatment-effect
estimates across the four scenarios at \(n=150,300,600\) per arm.
The estimates varied less among simulated datasets as sample size increased, indicating more precise estimation.

\begin{figure}[!ht]
\centering
\caption{Posterior net clinical benefit (NCB) by treatment scenario and sample size.}
\label{fig:sample-size-ncb}

\includegraphics[width=0.95\linewidth]{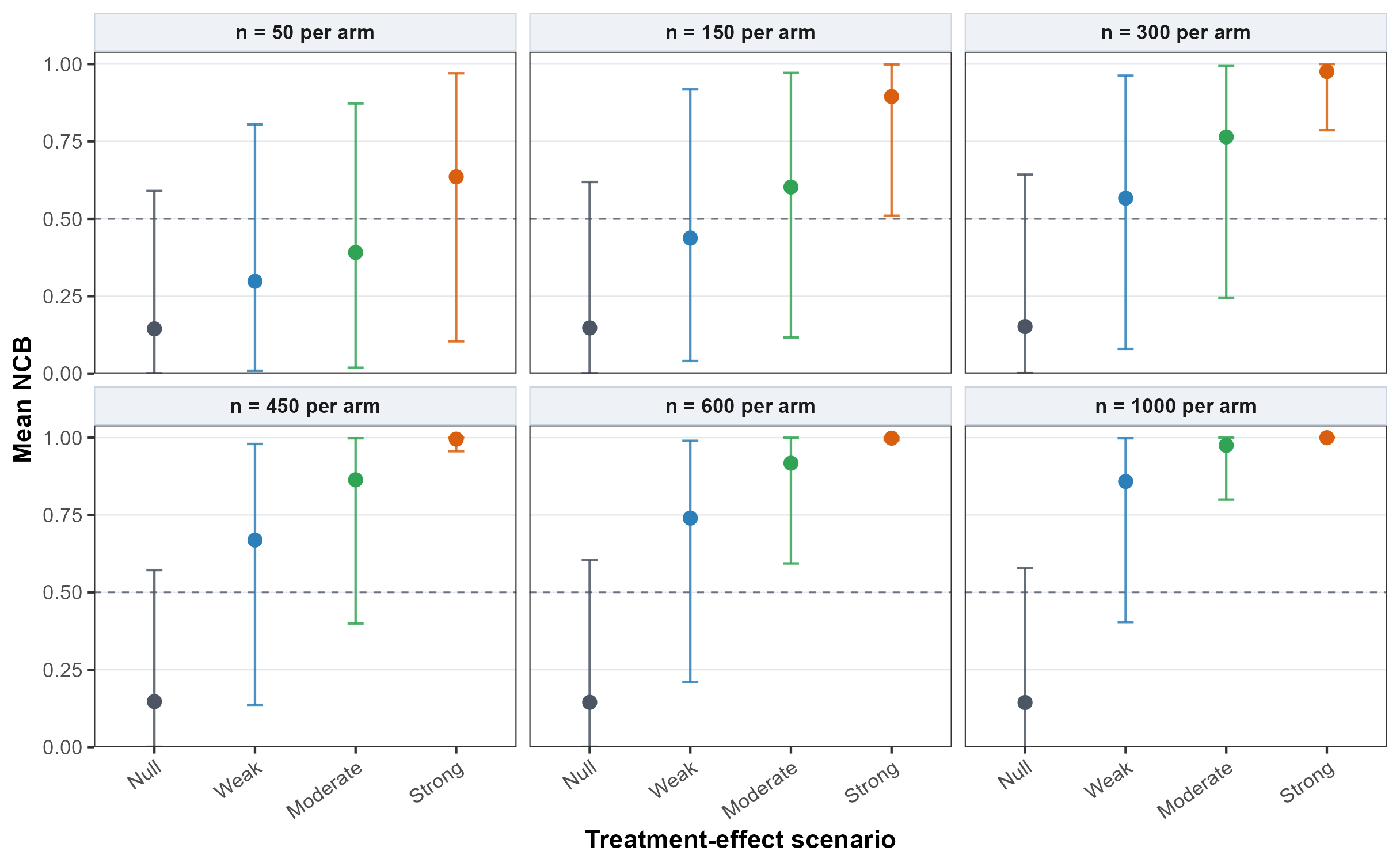}

\par\smallskip
\begin{minipage}{0.95\linewidth}
\footnotesize
Points show mean posterior NCB across 1000
completed simulation replicates per scenario and sample size.
Vertical intervals span the empirical 2.5th and 97.5th
percentiles of NCB across replicates. Panels correspond
to sample size per arm. The dashed horizontal line
marks NCB = 0.50.
\end{minipage}
\end{figure}

Mean posterior NCB remained low under the null scenario across all sample sizes, ranging from 0.144 to 0.152. Under non-null scenarios, mean NCB increased with both treatment-effect strength and sample size (Figure~\ref{fig:sample-size-ncb}). From \(n = 50\) to \(n = 1000\) per arm, mean NCB increased from 0.298 to 0.858 under the weak scenario, from 0.391 to 0.975 under the moderate scenario, and from 0.636 to 1.000 under the strong scenario. These results show that the posterior NCB estimand preserves the expected ordering of joint treatment benefit
while reflecting increased certainty as sample size grows. The correlation-sensitivity analysis described in
Section~\ref{data-generating-mechanism} showed an overall
increase in mean posterior NCB from 0.761 at the lowest
correlation setting, \(\rho=0\), to 0.849 at the highest setting,
\(\rho=0.9\), under the moderate treatment-effect scenario
at \(n=300\) per arm.
These results illustrate that stronger positive dependence
among benefit-oriented latent variables can increase the
posterior probability of simultaneous benefit, with the
data-generating treatment effects and sample size held fixed.

\section{Thrombolysis Case Study}\label{thrombolysis-case-study}

\subsection{Clinical Background}\label{clinical-background}

Deep vein thrombosis (DVT) occurs when a blood clot forms within the deep venous system, most commonly in the proximal veins of the lower extremity. DVT is the principal manifestation of venous thromboembolism (VTE), a spectrum that also encompasses pulmonary embolism and affects approximately one to two individuals per thousand per year in the U.S. \cite{CDC2025_VTE_FactsStats}. Untreated or inadequately managed proximal DVT carries the immediate risk of embolization to the pulmonary vasculature and the long-term risk of post-thrombotic syndrome (PTS), a chronic debilitating condition characterized by persistent leg pain, swelling, skin changes, and in severe cases venous ulceration that substantially impairs quality of life. The Acute Venous Thrombosis: Thrombus Removal with Adjunctive Catheter-Directed Thrombolysis (ATTRACT) trial was a large-scale, multicenter, randomized controlled trial comparing PCDT plus standard anticoagulation against standard anticoagulation alone in patients with proximal DVT \cite{vedantham2017}. To evaluate these potential benefits and harms jointly our analysis considers the negated six-month VCSS score, six-month Villalta severity category, and adjudicated bleeding
during follow-up. The endpoints and their model parameterizations
are summarized in Table \ref{tab:attract-endpoints}.

\subsection{ATTRACT}\label{attract}

The ATTRACT trial enrolled 692 patients with acute proximal DVT
randomized to PCDT plus anticoagulation (\(n = 336\)) or anticoagulation alone (\(n = 355\)), with 24-month follow-up \cite{vedantham2017}. The three endpoints and their model coding are described above and summarized in Table \ref{tab:attract-endpoints}. The complete-case analysis included 567 participants with all three endpoints at six months.

The joint model was fitted to the complete-case ATTRACT
dataset using the prior specification and ATTRACT sampling
settings described in Section~\ref{joint-likelihood-model}. The sampler produced no divergent transitions. For the treatment-effect and residual correlation
parameters, all \(\widehat{R}\) values were below 1.001, indicating agreement across sampling chains. Table \ref{tab:tab-attract-posterior} summarizes the posterior treatment effects. Thrombolysis produced a large and essentially certain improvement in venous severity (\(\hat{\beta}_c = 0.986\), 95\% CrI \([0.523, 1.452]\);
\(\Pr(\beta_c > 0 \mid \text{data}) \approx 1\)). The ordinal PTS endpoint showed a clinically meaningful shift toward lower severity categories (\(\hat{\beta}_o = 0.295\), 95\% CrI \([0.100, 0.488]\);
\(\Pr(\beta_o > 0 \mid \text{data}) = 0.998\)). The posterior for the
bleeding endpoint was centered below zero (\(\hat{\beta}_b = -0.107\),
95\% CrI \([-0.363, 0.159]\);
\(\Pr(\beta_b > 0 \mid \text{data}) = 0.209\)), consistent with the
known increase in bleeding risk due to thrombolysis. Marginal Bayesian
estimates agreed closely with single-endpoint frequentist models (Ordinary Least Squares (OLS),
probit GLM, ordered probit), suggesting that the joint structure
preserves the individual endpoint signals while adding a coherent
posterior dependence model. The fitted model estimates $\mathbf{\Omega}$, the correlation matrix of the latent variables after accounting for treatment. The reported correlations are posterior means of its off-diagonal entries, with corresponding 95\% credible intervals.

The continuous-ordinal latent variable correlation was strongly negative (\(\hat\rho_{co} = -0.593\), 95\% CrI \([-0.651, -0.529]\)), reflecting
co-occurring venous and functional benefit within subjects\cite{rutherford2000vcss,villalta1994,Kahn2009}. The
binary-continuous correlation was weakly negative
(\(\hat\rho_{cb} = -0.128\), 95\% CrI \([-0.245, -0.006]\)) and the
binary-ordinal correlation was moderately positive
(\(\hat\rho_{bo} = 0.239\), 95\% CrI \([0.090, 0.381]\)), indicating
that bleeding and PTS severity tend to co-occur within subjects after
conditioning on treatment.

The zero-threshold NCB was \[
\widehat{\mathrm{NCB}}(0, 0, 0)
= \Pr\!\left(\beta_c > 0,\; \beta_o >0,\; \beta_b > 0 \mid \text{data}\right)
= 0.209.
\] 
The bleeding component drives the low value almost entirely. Because both efficacy criteria are satisfied with near certainty, the NCB is approximately equal to the posterior probability that thrombolysis decreases bleeding risk ($\text{Pr}(\beta_b>\tau_b)= 0.209$).
\noindent
The threshold contour surface (Figure \ref{fig:fig-contour-attract}) makes the tradeoff between requiring efficacy benefit and accepting increased bleeding risk visible. As \(\tau_b\) decreases below zero, the bleeding criterion becomes less restrictive and NCB increases.

Because NCB is a summary of the joint posterior rather than
a parameter with its own posterior distribution, a conventional
95\% credible interval for NCB is not defined under this
formulation. Uncertainty in the individual treatment effects
is summarized by the 95\% equal-tailed credible intervals (ETI) in
Table~\ref{tab:tab-attract-posterior}, while NCB quantifies joint posterior support for
simultaneous benefit across all three endpoints.

\subsection{Sensitivity Analysis}\label{sensitivity-analysis}

\emph{Prior hyperparameter sensitivity.} Prior sensitivity was evaluated
using a one-at-a-time (OAT) grid around the default hyperparameter
configuration, with two additional composite settings that made all
weakly informative priors either wider or tighter. All 22 configurations
were fit to the complete-case ATTRACT data under the same MCMC settings
used in the primary analysis; Table \ref{tab:tab-prior-sensitivity} provides a compact family-level summary and Figure
\ref{fig:fig-prior-sensitivity-ncb} shows the configuration-level NCB pattern. Across OAT configurations,
\(\widehat{\mathrm{NCB}}(0, 0, 0)\) ranged from 0.194 to 0.335. The all-wide composite analysis, which used diffused and less informative priors, produced NCB = \(0.204\), nearly identical to the reference value of 0.212. In contrast, the all-tight composite analysis used priors with smaller standard deviations and produced the largest NCB = 0.335. This is due to the tighter priors pulling bleeding treatment-effect estimate closer to the zero-threshold criterion, increasing the joint posterior probability of NCB\cite{gelman2013bayesian}. Across the 22 prior configurations, posterior means ranged from 0.665 to 1.195 for \(\beta_c\), from \(-0.113\) to \(-0.055\) for \(\beta_b\), and from 0.234 to 0.440 for \(\beta_o\). All 22 configurations produced zero divergent transitions and had all \(\widehat{R}\) values below 1.006,
supporting convergence across the prior configurations.

\emph{Non-normal data-generating mechanism.} The joint model assumes a
normal marginal distribution for the continuous endpoint. Because VCSS is bounded and right-skewed, we assessed robustness to continuous-endpoint misspecification using a simulation study with \(n = 300\) per arm and 250 distinct simulated datasets per DGM-by-scenario cell. In this sensitivity analysis, we replaced the continuous endpoint’s normal data-generating distribution with Poisson, zero-inflated Poisson, or negative-binomial distributions, while keeping the binary and ordinal outcome mechanisms unchanged. Dependence was induced through the correlated latent vector: its continuous component entered the count log-rate, and its other components generated the binary and ordinal outcomes.
\noindent
This analysis isolates whether skewed or zero-inflated continuous endpoints materially change NCB behavior when the binary and ordinal components remain aligned with the intended favorable treatment profile. Across these DGMs, the direction of the NCB conclusions was governed primarily by the binary safety effect rather than by the marginal form of the continuous endpoint, supporting the interpretation that the ATTRACT result is not driven by continuous-endpoint distributional misspecification.

Across the non-normal DGMs, NCB preserved the expected ordering
across treatment-effect scenarios. Mean NCB ranged from 0.129 under the
null scenario to 0.963 under the strong scenario for the Poisson DGM,
from 0.130 to 0.947 for the zero-inflated Poisson DGM, and from 0.086 to
0.722 for the negative-binomial DGM. Recovered treatment effects also
followed the intended scenario ordering. In the strong scenario, the
recovered effects for \(\beta_c\), \(\beta_b\), and \(\beta_o\) were
\(0.908\), \(0.357\), and \(0.287\) under the Poisson DGM; \(1.087\),
\(0.354\), and \(0.291\) under the zero-inflated Poisson DGM; and
\(0.767\), \(0.349\), and \(0.300\) under the negative-binomial DGM,
respectively. These results support the interpretation that the
qualitative NCB behavior is not driven by the normal working model for
the continuous endpoint. Table~\ref{tab:tab-nonnormal-sensitivity} summarizes treatment-effect bias under the non-normal DGMs; binary and ordinal bias remained small, while continuous-endpoint bias varied more across DGMs because count-like outcomes were fit using the working normal continuous-endpoint model. Figure~\ref{fig:nonnormal-ncb} shows the NCB pattern across scenarios.

We also evaluated sensitivity to sparse ordinal categories and alternative category structures, including three-category, five-category, and reversed-sparsity settings. Across these settings, treatment-effect bias remained small and NCB preserved the expected ordering from null to strong treatment-effect scenarios. Details are provided in the Supplementary Material Section~\ref{supp:Sparse-Ordinal}.

\section{Discussion}\label{discussion}

We developed a Bayesian joint modeling framework to estimate NCB for a collection of mixed clinical endpoints. The framework illustrated in this paper jointly incorporates a continuous efficacy endpoint, an ordinal functional endpoint, and a binary safety endpoint through a correlated latent structure. It estimates all treatment effects and dependence parameters simultaneously using a Bayesian framework (using Stan), and defines NCB as a posterior probability. The approach yields a single benefit-risk summary that avoids collapsing endpoints into an ad hoc composite before modeling, and does not require eliciting patient-specific utility weights.

The zero-threshold NCB requires treatment benefit on every selected endpoint. In ATTRACT, the model gives strong posterior evidence that PCDT improves venous severity and shifts PTS severity toward lower categories, but limited support for a reduction in bleeding. The resulting NCB of 0.209 therefore reflects the requirement for simultaneous efficacy and safety benefit. When some bleeding worsening is considered acceptable, NCB can be evaluated at thresholds that permit that worsening while retaining specified efficacy requirements. The contour surface in Figure~\ref{fig:fig-contour-attract} shows how posterior support for meeting these requirements changes with the minimum benefits required and the degree of bleeding worsening tolerated.

Threshold selection remains an important clinical decision problem outside of the scope of this work. In this paper however, the zero-threshold NCB serves as a reference estimand and the contour surface is used to explore sensitivity to threshold choice. A strength of this method is that stakeholders, such as the clinician or the patient, can choose specific threshold triples \((\tau_c^*, \tau_o^*, \tau_b^*)\) for decision-making specific to their own criteria. 

The proposed NCB also occupies a distinct position relative to preference-weighted benefit-risk approaches. Multicriteria and utility-based frameworks, including approaches such as Li et al.~\cite{li2019}, can incorporate patient or stakeholder preferences through weights, partial value functions, or acceptability criteria. Those methods are valuable when the goal is to rank or choose treatments under an explicitly elicited preference structure. In contrast, the proposed NCB does not require patient-specific utility weights. It defines benefit-risk evidence as a posterior probability that treatment effects jointly satisfy prespecified directional or threshold criteria. This makes the estimand useful when investigators want a model-based probability statement about simultaneous benefit across endpoints, while leaving preference elicitation and formal threshold selection as complementary decision-analysis tasks.

The simulation study demonstrated that the proposed joint model recovers all three treatment effects with negligible bias across the evaluated sample sizes and scenarios. The NCB finite-sample behavior was well-discriminating: mean NCB remained low under the null scenario across sample sizes and increased with both sample size and treatment-effect strengths. In the ATTRACT application, the endpoint-specific posterior summaries showed favorable venous and Villalta effects but the unfavorable bleeding illustrated how positive results from some endpoints can temper the NCB with an endpoint with unfavorable results which is important for obtaining a measure of ``net'' clinical benefit. Section~\ref{sensitivity-analysis} demonstrated that the NCB conclusion was stable in terms of choice of prior configurations.

The zero-threshold NCB presented in this manuscript under the ATTRACT example yields a clinically interpretable result: thrombolysis achieves near-certain venous improvement and functional benefit (\(\mathrm{P}(\beta_c > 0 \mid \text{data}) \approx 1.000\); \(\mathrm{P}(\beta_o > 0) = 0.998\)) but decreases bleeding risk with posterior probability 0.209. The resulting NCB (0.209) reflects this tradeoff directly. However, this zero-threshold NCB is a reference case rather than the only scientifically relevant definition of NCB. In applications where some degree of safety worsening may be clinically acceptable in exchange for efficacy gains, NCB can be evaluated at thresholds guided by clinical expertise, institutional standards, and the decision context. Together, these results support the proposed NCB as a coherent posterior summary for mixed benefit-risk endpoints. 

This work has several limitations. This model assumes a common latent correlation structure across subjects and does not capture individual-level heterogeneity in the dependence among endpoints. Evidence of robustness is limited to the data-generating settings examined in the sensitivity analyses. Finally, the ATTRACT application used complete cases, which may limit the generalizability of its findings.

Future work will examine NCB extensions to more endpoints, incorporating individual-level heterogeneity through random effects, and richer classes of outcome distributional types such as survival and longitudinal endpoints. Clinically justified thresholds can also be developed through formal decision analysis, health economic models, or elicitation of acceptable benefit-risk tradeoffs from patient and clinician panels~\cite{Kim2020}.

\bmsection*{Acknowledgements}

The authors gratefully acknowledge Drs. Suresh Vedantham, Akhilesh Sista, and Sunil Rao for their expert advice on clinically relevant threshold values and for helpful comments and discussions on this work. This manuscript was prepared using ATTRACT Research Materials obtained from the NHLBI Biologic Specimen and Data Repository Information Coordinating Center and does not necessarily reflect the opinions or views of ATTRACT or the NHLBI.

\bmsection*{Data Availability Statement}

The ATTRACT trial data analyzed in this study were obtained through the National Heart, Lung, and Blood Institute's Biologic Specimen and Data Repository Information Coordinating Center. Researchers may apply for access through the BioLINCC ATTRACT study page, subject to BioLINCC's approval requirements and a research materials distribution agreement. 

\bmsection*{Conflict of Interest Statement}

The authors declare no conflicts of interest.

\clearpage
\renewcommand{\thepagedef}{}

\bibliography{references}


\clearpage
\begin{table}[p]
\centering
\caption{Data-generating treatment effects for the four simulation scenarios.}
\label{tab:tab-sim-scenarios}

\begin{tabular}{lccc}
\toprule
Scenario & $\beta_c$ & $\beta_b$ & $\beta_o$ \\
\midrule
Null     & 0.00& 0.00&  0.00 \\
Weak     & 0.125& 0.125& 0.10 \\
Moderate & 0.187& 0.187& 0.15 \\
Strong   & 0.35 & 0.35 & 0.28 \\
\bottomrule
\end{tabular}

\vspace{0.5em}

\begin{minipage}{0.85\linewidth}
\footnotesize
Favorable treatment effects satisfy $\beta_c > 0$, $\beta_b > 0$, and $\beta_o > 0$.
The correlation structure is $\rho_{cb} = 0.30$, $\rho_{co} = -0.40$, and $\rho_{bo} = 0.20$.
The simulation used $n = (50, 150, 300, 450, 600, 1000)$ per arm and 1000 independent datasets per scenario by sample size combination.
\end{minipage}
\end{table}

\clearpage
\begin{table}
\centering
\caption{ATTRACT endpoints, endpoint types, model parameters, and NCB criteria.}
\label{tab:attract-endpoints}

\begin{tabularx}{\linewidth}{l l X X}
\toprule
Endpoint & Type & Model parameter & NCB criterion \\
\midrule
VCSS improvement
& Continuous
& $\beta_c$
& $\beta_c > \tau_c$ \\

Villalta PTS improvement
& Ordinal, $K = 4$
& $\beta_o$ (probit shift)
& $\beta_o > \tau_o$ \\

Bleeding reduction
& Binary
& $\beta_b$
& $\beta_b > \tau_b$ \\
\bottomrule
\end{tabularx}

\vspace{0.5em}

\begin{minipage}{0.92\linewidth}
\footnotesize
Endpoints are oriented so that positive treatment effect coefficients indicate benefit. Thresholds \(\tau_c\), \(\tau_o\), and
\(\tau_b\) are user-specified values on the corresponding
favorable-direction scales. Negative thresholds can represent tolerated
worsening, whereas positive thresholds can represent required benefit.
\end{minipage}

\end{table}

\clearpage
\begin{table}[p]
\centering
\caption{Posterior estimates, ATTRACT application.}
\label{tab:tab-attract-posterior}

\begin{tabular}{lccc}
\toprule
Parameter & Posterior mean & Posterior SD & 95\% CrI \\
\midrule
$\beta_c$ (VCSS, venous severity)        &  0.986 & 0.237 & [0.523, 1.452] \\
$\beta_b$ (bleeding, favorable direction) & -0.107 & 0.134 & [-0.363, 0.159] \\
$\beta_o$ (PTS, favorable direction)      &  0.295 & 0.099 & [0.100, 0.488] \\
$\sigma_c$ (residual SD, VCSS)           &  2.948 & 0.086 & [2.785, 3.122] \\
$\rho_{co}$ (venous-functional)           & -0.593 & 0.031 & [-0.651, -0.529] \\
$\rho_{cb}$ (venous-bleeding)             & -0.128 & 0.061 & [-0.245, -0.006] \\
$\rho_{bo}$ (bleeding-functional)         &  0.239 & 0.075 & [0.090, 0.381] \\
\bottomrule
\end{tabular}

\vspace{0.5em}

\begin{minipage}{0.92\linewidth}
\footnotesize
\end{minipage}
\end{table}

\clearpage
\section*{Figures}

\clearpage

\clearpage
\section*{Supplementary Material}
\addcontentsline{toc}{section}{Supplementary Material}

\setcounter{table}{0}
\renewcommand{\thetable}{S\arabic{table}}

\setcounter{figure}{0}
\renewcommand{\thefigure}{S\arabic{figure}}

\begin{sidewaystable}[htbp]
\centering
\caption{Prior hyperparameter sensitivity summary, ATTRACT application.}
\label{tab:tab-prior-sensitivity}

\small
\begin{tabular}{lcccccccc}
\toprule
Prior family
& No. configs
& NCB range
& $\beta_c$ range
& $\beta_b$ range
& $\beta_o$ range
& Max $\hat{R}$
& Min ESS
& Max divergences \\
\midrule
Intercept prior scale
  & 5 & 0.212--0.271 & 0.665--1.002
  & $-0.110$--$-0.079$ & 0.234--0.300
  & 1.0053 & 1217 & 0 \\

Treatment-effect prior scale
  & 4 & 0.194--0.217 & 0.796--0.994
  & $-0.109$--$-0.105$ & 0.251--0.296
  & 1.0024 & 1521 & 0 \\

Ordinal cutpoint prior scale
  & 4 & 0.205--0.298 & 0.964--1.195
  & $-0.110$--$-0.073$ & 0.281--0.440
  & 1.0034 & 1575 & 0 \\

Continuous SD prior scale
  & 4 & 0.209--0.216 & 0.980--0.986
  & $-0.108$--$-0.106$ & 0.294--0.299
  & 1.0045 & 1478 & 0 \\

Correlation prior LKJ eta
  & 3 & 0.208--0.214 & 0.981--0.986
  & $-0.105$--$-0.102$ & 0.294--0.298
  & 1.0019 & 1510 & 0 \\

Composite prior settings
  & 2 & 0.204--0.335 & 0.707--1.007
  & $-0.113$--$-0.055$ & 0.290--0.358
  & 1.0021 & 1339 & 0 \\
\bottomrule
\end{tabular}

\vspace{0.5em}

\begin{minipage}{0.92\linewidth}
\footnotesize
Each row summarizes one family of prior perturbations. The
default configuration is $\sigma_\alpha = 2$, $\sigma_\beta = 2$,
$\sigma_\kappa = 1$, $\sigma_\sigma = 2$, and LKJ $\eta = 2$.
NCB denotes $\mathrm{NCB}(0,0,0)$.
\end{minipage}
\end{sidewaystable}

\begin{table}[htbp]
\centering
\caption{Parameter recovery from 1,000 simulated datasets per scenario and sample size.}
\label{tab:tab-param-recovery}
\begin{tabular}{lccc}
\toprule
Scenario & $\beta_c$ bias (SD) & $\beta_b$ bias (SD) & $\beta_o$ bias (SD) \\
\midrule
\multicolumn{4}{l}{\textbf{$n = 150$ per arm}} \\
Null & -0.003 (0.112) & 0.004 (0.144) & -0.002 (0.128) \\
Weak & -0.004 (0.112) & 0.006 (0.141) & -0.002 (0.127) \\
Moderate & -0.004 (0.112) & 0.007 (0.142) & -0.001 (0.128) \\
Strong & -0.004 (0.112) & 0.007 (0.145) & -0.001 (0.129) \\
\midrule
\multicolumn{4}{l}{\textbf{$n = 300$ per arm}} \\
Null & 0.001 (0.085) & 0.003 (0.107) & 0.000 (0.094) \\
Weak & 0.001 (0.085) & 0.003 (0.109) & -0.001 (0.094) \\
Moderate & 0.001 (0.084) & 0.002 (0.108) & -0.001 (0.094) \\
Strong & 0.001 (0.084) & 0.001 (0.108) & -0.001 (0.097) \\
\midrule
\multicolumn{4}{l}{\textbf{$n = 600$ per arm}} \\
Null & -0.003 (0.059) & 0.002 (0.071) & -0.002 (0.064) \\
Weak & -0.003 (0.059) & 0.002 (0.071) & -0.002 (0.066) \\
Moderate & -0.003 (0.059) & 0.002 (0.071) & -0.002 (0.065) \\
Strong & -0.003 (0.058) & 0.002 (0.071) & -0.002 (0.063) \\
\bottomrule
\end{tabular}
\end{table}

\noindent\begin{minipage}{\linewidth}
\centering 
\includegraphics[width=1\linewidth]{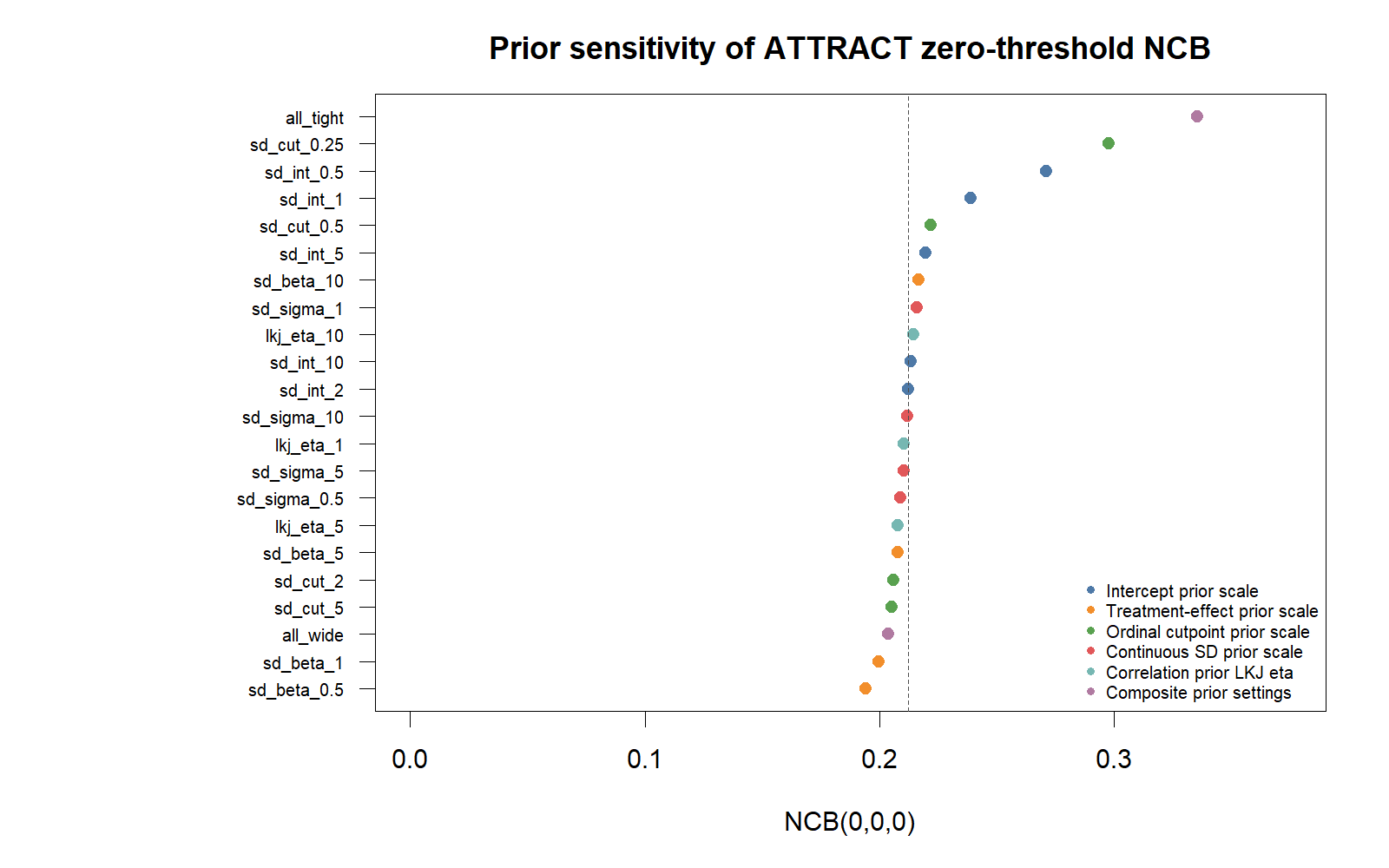}

\captionof{figure}{Prior sensitivity of zero-threshold NCB in the ATTRACT application. Points show NCB(0,0,0) under each prior configuration. The vertical dashed line marks the default prior configuration.}\label{fig:fig-prior-sensitivity-ncb}
\end{minipage}

\begin{table}[!htbp]
\centering
\caption{Non-normal continuous-endpoint sensitivity analysis with a Normal reference.}
\label{tab:tab-nonnormal-sensitivity}
\small
\setlength{\tabcolsep}{4pt}
\begin{tabular}{llcccc}
\toprule
DGM & Scenario &
Mean NCB [2.5th, 97.5th pct.] &
$\beta_c$ bias (SD) &
$\beta_b$ bias (SD) &
$\beta_o$ bias (SD) \\
\midrule
Normal & Null     & 0.152 [0.001, 0.643] &  0.001 (0.085) &  0.003 (0.107) &  0.000 (0.094) \\
Normal & Weak     & 0.567 [0.080, 0.963] &  0.001 (0.085) &  0.003 (0.109) & -0.001 (0.094) \\
Normal & Moderate & 0.765 [0.245, 0.994] &  0.001 (0.084) &  0.002 (0.108) & -0.001 (0.094) \\
Normal & Strong   & 0.976 [0.786, 1.000] &  0.001 (0.084) &  0.001 (0.108) & -0.001 (0.097) \\
\midrule
Negative binomial & Null     & 0.086 [0.000, 0.400] & -0.799 (0.968) &  0.001 (0.095) &  0.017 (0.092) \\
Negative binomial & Weak     & 0.316 [0.011, 0.830] & -0.298 (0.990) &  0.002 (0.096) &  0.020 (0.092) \\
Negative binomial & Moderate & 0.448 [0.034, 0.923] & -0.096 (0.945) &  0.000 (0.096) &  0.019 (0.091) \\
Negative binomial & Strong   & 0.722 [0.122, 0.990] &  0.417 (0.892) & -0.001 (0.099) &  0.020 (0.092) \\
\midrule
Poisson & Null     & 0.129 [0.001, 0.519] & -0.054 (0.354) &  0.006 (0.095) &  0.012 (0.092) \\
Poisson & Weak     & 0.516 [0.056, 0.910] &  0.209 (0.335) &  0.008 (0.096) &  0.011 (0.092) \\
Poisson & Moderate & 0.711 [0.191, 0.977] &  0.313 (0.323) &  0.007 (0.095) &  0.009 (0.092) \\
Poisson & Strong   & 0.963 [0.764, 1.000] &  0.558 (0.312) &  0.007 (0.098) &  0.007 (0.093) \\
\midrule
Zero-inflated Poisson & Null     & 0.130 [0.000, 0.559] & -0.127 (0.503) &  0.004 (0.095) &  0.014 (0.092) \\
Zero-inflated Poisson & Weak     & 0.475 [0.048, 0.903] &  0.221 (0.483) &  0.006 (0.095) &  0.014 (0.092) \\
Zero-inflated Poisson & Moderate & 0.671 [0.160, 0.979] &  0.383 (0.476) &  0.004 (0.096) &  0.013 (0.093) \\
Zero-inflated Poisson & Strong   & 0.947 [0.688, 1.000] &  0.737 (0.448) &  0.004 (0.098) &  0.011 (0.093) \\
\bottomrule
\end{tabular}

\vspace{0.4em}
\begin{minipage}{0.96\linewidth}
\footnotesize
NCB entries give the mean across replicates, with the 2.5th and 97.5th
percentiles of replicate-level NCB estimates in brackets. These are empirical
percentile intervals, not Bayesian credible intervals. We define treatment-effect bias
as the recovered posterior mean minus the true treatment effect;
the across-replicate standard deviation is shown in parentheses. The Normal
rows summarize 1,000 simulations per scenario; each non-normal row
summarizes 250 simulations.
\end{minipage}
\end{table}

\begin{figure}
\centering
\includegraphics[width=\linewidth]{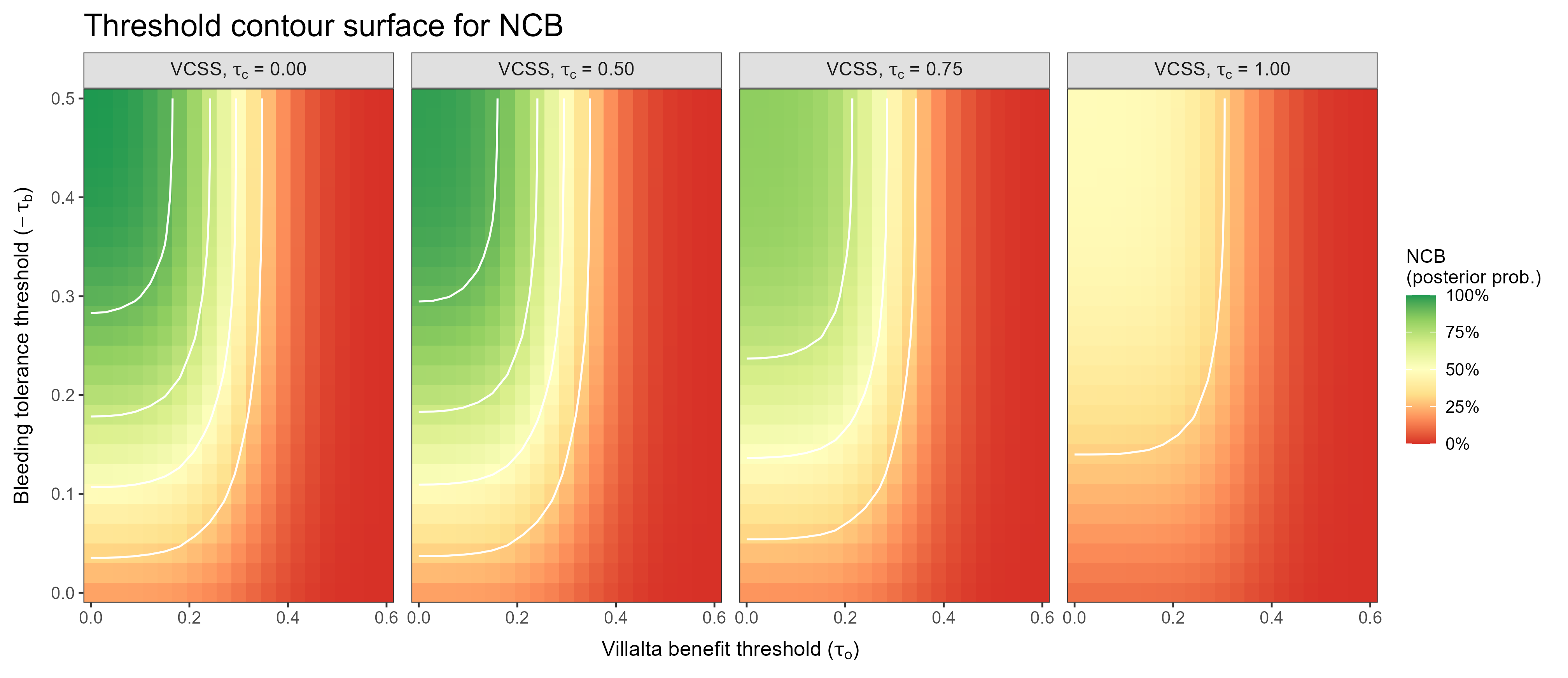}
\caption{NCB threshold contour surface, ATTRACT application.
Each panel fixes the continuous efficacy threshold $\tau_c$.
Color shows the posterior probability that PCDT simultaneously
satisfies all three NCB criteria across Villalta benefit thresholds
$\tau_o$ and bleeding tolerances $-\tau_b$.
White contour curves mark 30\%, 50\%, 70\%, and 90\% posterior
probabilities.}
\label{fig:fig-contour-attract}
\end{figure}

\begin{figure}
\centering
\includegraphics[width=0.90\linewidth]{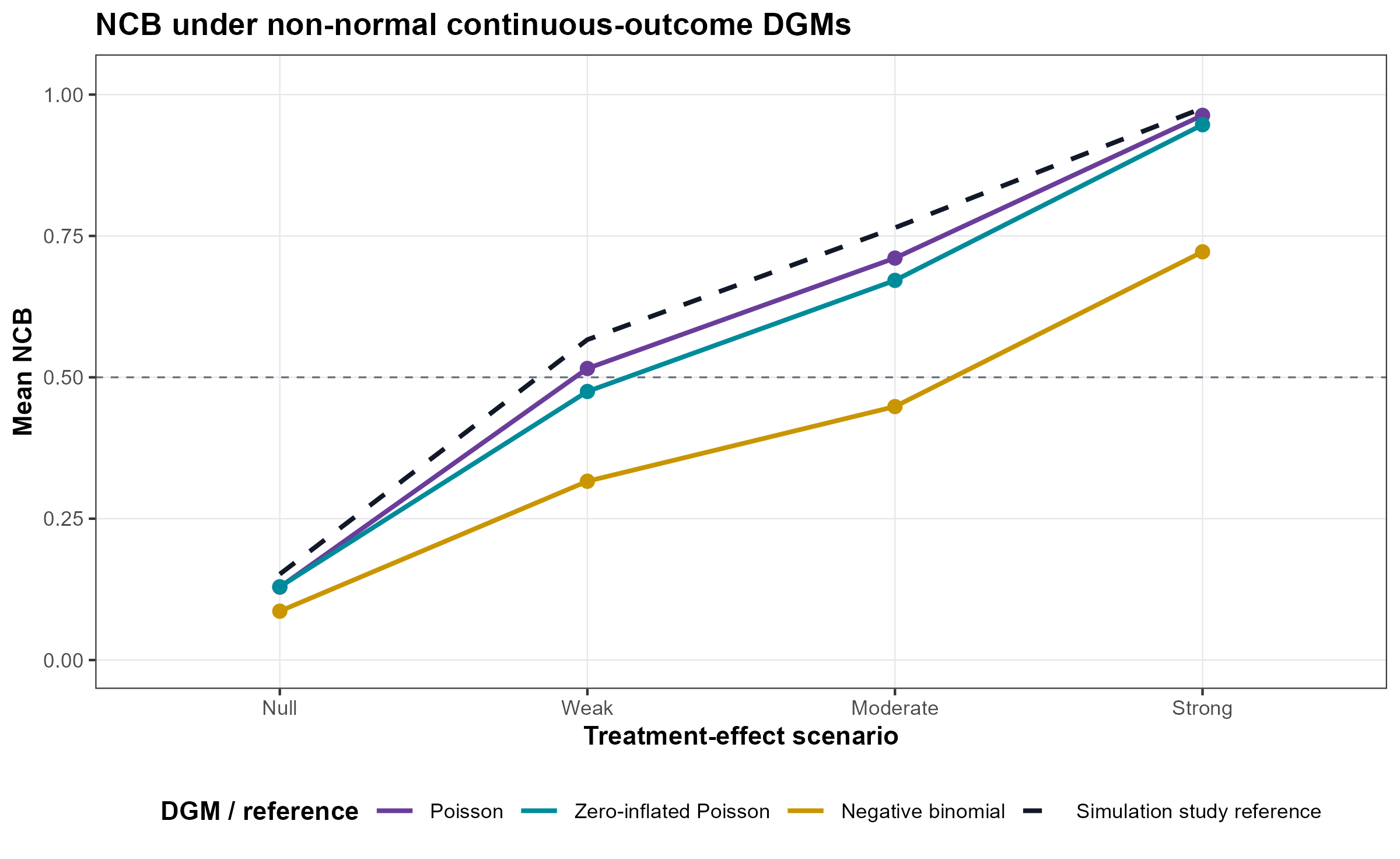}
\caption{Non-normal continuous-endpoint sensitivity analysis. Mean NCB is shown across treatment-effect scenarios for the retained Poisson, zero-inflated Poisson, and negative-binomial data-generating mechanisms.}
\label{fig:nonnormal-ncb}
\end{figure}

\begin{table}
\centering
\caption{Sparse ordinal-category sensitivity analysis with treatment-effect bias.}
\label{tab:tab-sparse-ordinal-sensitivity}

\small
\begin{tabular}{llccccc}
\toprule
Configuration & Scenario & Replicates & Mean NCB & $\beta_c$ bias (SD) & $\beta_b$ bias (SD) & $\beta_o$ bias (SD) \\
\midrule
3-category collapse & Null     & 985  & 0.148 &  0.001 (0.082) &  0.001 (0.099) &  0.012 (0.102) \\
3-category collapse & Weak     & 987  & 0.565 &  0.001 (0.082) &  0.001 (0.100) &  0.013 (0.103) \\
3-category collapse & Moderate & 988  & 0.759 &  0.001 (0.082) &  0.002 (0.101) &  0.015 (0.104) \\
3-category collapse & Strong   & 986  & 0.969 &  0.001 (0.082) &  0.002 (0.101) &  0.014 (0.105) \\
\midrule
Five-category ordinal & Null     & 1000 & 0.160 &  0.011 (0.096) & 0.003 (0.112) & 0.021 (0.105) \\
Five-category ordinal & Weak     & 1000 & 0.591 &  0.009 (0.097) & 0.001 (0.117) & 0.020 (0.105) \\
Five-category ordinal & Moderate & 1000 & 0.781 &  0.010 (0.095) & 0.001 (0.120) & 0.021 (0.106) \\
Five-category ordinal & Strong   & 1000 & 0.976 &  0.008 (0.092) & 0.001 (0.118) & 0.019 (0.107) \\
\midrule
Reversed sparsity & Null     & 1000 & 0.132 & -0.003 (0.083) & -0.003 (0.100) & -0.007 (0.098) \\
Reversed sparsity & Weak     & 1000 & 0.535 & -0.003 (0.083) & -0.003 (0.101) & -0.008 (0.099) \\
Reversed sparsity & Moderate & 1000 & 0.735 & -0.004 (0.084) & -0.001 (0.102) & -0.008 (0.099) \\
Reversed sparsity & Strong   & 1000 & 0.967 & -0.004 (0.084) & -0.001 (0.102) & -0.009 (0.097) \\
\bottomrule
\end{tabular}

\vspace{0.5em}
\begin{minipage}{0.92\linewidth}
\footnotesize
Each row summarizes completed simulation replicates for one
sparse-ordinal configuration and treatment-effect scenario. Bias is defined as
the recovered favorable-direction posterior mean minus the true scenario-specific treatment effect; across-replicate standard deviations are
shown in parentheses.
\end{minipage}
\end{table}

\FloatBarrier
\subsection{Conditional Likelihoods calculations}\label{supp:conditional-likelihood}
\emph{Binary contribution conditional on the continuous endpoint.} From
the bivariate margin of \(\boldsymbol{\Omega}\),

\begin{equation}\label{binary-conditional-latent}
Z_{b,i}\mid Z_{c,i}=z_c,\boldsymbol{\theta}
\sim
\mathcal{N}\!\left(
\underbrace{\rho_{cb}z_c}
_{\mu_b^*(z_c,\boldsymbol{\theta})},
\;1-\rho_{cb}^2
\right).
\end{equation}
The conditional binary event probability is
\begin{equation}\label{binary-conditional-probability}
\Pr(Y_{b,i}=1\mid Z_{c,i}=z_c,T_i,\boldsymbol{\theta})
=
\Phi\!\left(
\frac{\alpha_b-\beta_bT_i+\mu_b^*(z_c,\boldsymbol{\theta})}
{\sqrt{1-\rho_{cb}^2}}
\right).
\end{equation}
\emph{Ordinal contribution conditional on both endpoints.} From the trivariate normal conditional distribution,
\begin{equation}\label{ordinal-conditional-latent}
Z_{o,i}\mid Z_{c,i}=z_c,Z_{b,i}=z_b,\boldsymbol{\theta}
\sim
\mathcal{N}\!\left(
m_o(z_c,z_b,\boldsymbol{\theta}),s_o^2
\right),
\end{equation}
where
\begin{equation}\label{ordinal-conditional-mean}
m_o(z_c,z_b,\boldsymbol{\theta})
=
\frac{
z_c(\rho_{co}-\rho_{bo}\rho_{cb})
+z_b(\rho_{bo}-\rho_{co}\rho_{cb})
}{
1-\rho_{cb}^2
},
\end{equation}
and 
\begin{equation}\label{ordinal-conditional-variance}
s_o^2
=
1-
\frac{
\rho_{co}^2+\rho_{bo}^2
-2\rho_{co}\rho_{cb}\rho_{bo}
}{
1-\rho_{cb}^2
}.
\end{equation}
The conditional variance, \(s_o^2\), does not depend on \(z_c\) or \(z_b\), so it is constant across subjects and quadrature nodes. The ordinal cell
probability is
\begin{equation}\label{ordinal-conditional-probability}
\Pr(Y_{o,i}=k\mid Z_{c,i}=z_c,Z_{b,i}=z_b,T_i,\boldsymbol{\theta})
=
\Phi\!\left(
\frac{\kappa_k+\beta_oT_i-m_o(z_c,z_b,\boldsymbol{\theta})}{s_o}
\right)
-
\Phi\!\left(
\frac{\kappa_{k-1}+\beta_oT_i-m_o(z_c,z_b,\boldsymbol{\theta})}{s_o}
\right).
\end{equation}

By the Tower Property, we have
\begin{equation}\label{ordinal-marginalization}
p_o(Y_{o,i}=k\mid Y_{c,i},Y_{b,i},T_i,\boldsymbol{\theta})
=
\mathbb{E}\!\left[
\Pr(Y_{o,i}=k\mid Z_{c,i},Z_{b,i},T_i,\boldsymbol{\theta})
\;\middle|\;
Z_{c,i},Y_{b,i},T_i,\boldsymbol{\theta}
\right].
\end{equation}
The conditional normal distribution in
\eqref{binary-conditional-latent} is truncated to
\((-\alpha_b+\beta_bT_i,\infty)\) when \(Y_{b,i}=1\),
or to \((-\infty,-\alpha_b+\beta_bT_i]\) when \(Y_{b,i}=0\),
and normalized over the corresponding interval.
Using \(Q\)-point Gauss-Legendre (GL) quadrature: 
\begin{equation}\label{glquad}
p_o(Y_{o,i}=k\mid Y_{c,i},Y_{b,i},T_i,\boldsymbol{\theta})
\approx
\sum_{q=1}^{Q}w_q\,
\Pr\!\left(
Y_{o,i}=k\mid
Z_{c,i}=z_{c,i},Z_{b,i}=z_{b,iq},T_i,\boldsymbol{\theta}
\right),
\end{equation}
where \(w_q\) are the unit-interval quadrature weights,
with \(\sum_{q=1}^{Q}w_q=1\).
The subject-specific latent nodes \(z_{b,iq}\) are obtained
by mapping the unit-interval nodes through the inverse CDF
of the conditional truncated normal distribution described above.
The unit-interval nodes and weights are computed in R using
the \texttt{statmod} package and passed as data to Stan.

\newpage

\subsection{Sparse Ordinal Category Sensitivity.}\label{supp:Sparse-Ordinal} 
\begin{figure}
\centering
\caption{Observed Villalta categories and ordinal sensitivity settings.}
\label{fig:sparse-category-percentages}

\includegraphics[width=0.70\linewidth]{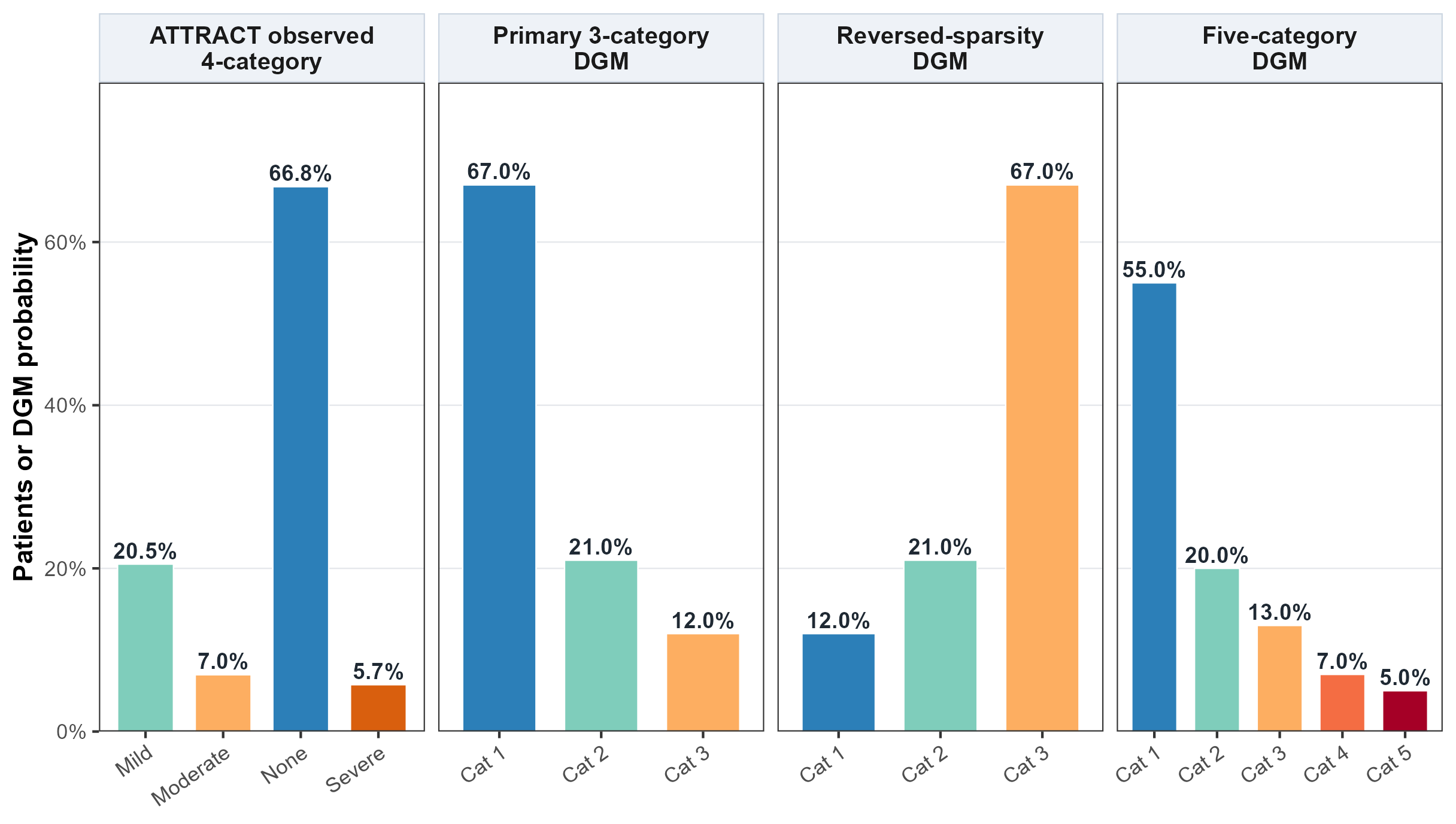}

\par\smallskip
\begin{minipage}{0.90\linewidth}
\footnotesize
Bars show the observed six-month ATTRACT
Villalta category percentages and the control-arm category
probabilities under the null for the three ordinal
sensitivity settings. DGM denotes data-generating mechanism.
\end{minipage}
\end{figure}

The observed ATTRACT six-month Villalta distribution was sparse in the upper severity categories: 66.8\% no PTS, 20.5\% mild PTS, 7.0\% moderate PTS, and 5.7\% severe PTS. We therefore evaluated ordinal sensitivity under three category-structure settings: a three-category collapsed structure, a reversed-sparsity three category distribution, and a five-category ordinal distribution. Each setting used \(n = 300\) participants per arm with 1000 distinct simulated datasets per treatment-effect scenario. The category percentages for the observed ATTRACT data and the sensitivity analysis discussed here are shown in Figure~\ref{fig:sparse-category-percentages}. 

Across these sparse-category settings, NCB preserved the expected ordering from
null to strong treatment-effect scenarios and can be read against the
four-category \(n = 300\) reference for each scenario. In the strong scenario, mean NCB was \(0.969\) for the three-category collapse, \(0.976\) for the five-category setting, and \(0.967\) under reversed sparsity. Ordinal treatment-effect bias was small in magnitude but changed with the category structure: \(0.012\) to \(0.015\) for the three-category collapse, \(0.019\) to \(0.021\) for the five-category setting, and \(-0.007\) to \(-0.009\) under reversed sparsity. The three-category collapse setting had some modest issues related to divergence in fewer than 20 of the 1000 different datasets tested for each scenario. Although modest, this reflects issues related to information loss when ordinal endpoints are compressed into fewer categories. Overall, the findings in this sparse category sensitivity analysis indicate that sparse ordinal categories can induce some ordinal treatment-effect bias, but does not alter the qualitative NCB ordering in the simulation settings studied. Endpoint-specific bias under the sparse ordinal configurations is summarized in Table~\ref{tab:tab-sparse-ordinal-sensitivity}; the ordinal bias remained modest across configurations.

\end{document}